\documentclass[%
reprint,
amsmath,amssymb,
aps,prd,nofootinbib,superscriptaddress
]{revtex4-2}
\usepackage{amsmath}
\usepackage{amssymb}
\usepackage{amsfonts}
\usepackage[utf8]{inputenc}
\usepackage[T1]{fontenc}
\usepackage{mathrsfs}
\usepackage{anyfontsize}
\usepackage[format=plain,justification=justified]{subcaption}
\usepackage{ragged2e}
\usepackage{url}
\usepackage[dvipsnames]{xcolor}
\usepackage{txfonts}
\usepackage{tensor}
\usepackage{bm}
\usepackage{graphicx}
\usepackage{epstopdf}
\usepackage{dcolumn}
\usepackage[linktocpage,breaklinks]{hyperref}
\usepackage{enumerate}

\hypersetup{colorlinks=true, citecolor=blue, linkcolor=blue,
	urlcolor=blue}

\newcommand{\beq}{\begin{equation}}
\newcommand{\eeq}{\end{equation}}
\newcommand{\beqn}{\begin{eqnarray}}
\newcommand{\eeqn}{\end{eqnarray}}
\newcommand{\beqs}{\begin{subeqnarray}}
\newcommand{\eeqs}{\end{subeqnarray}}

\newcommand{\bh}{\text{bh}}

\newcommand{\inn}{\text{in}}

\begin{document}
	\title{Can matter surrounding a black hole be modeled by a perfect fluid?}

	\author{Dylan S. Fonseca}
\email{dylan.fonseca@icen.ufpa.br}\affiliation{
		Programa de P\'{o}s-Gradua\c{c}\~{a}o em F\'{i}sica, Universidade Federal do Par\'{a}, 66075-110, Bel\'{e}m, PA, Brazil
	}
    \author{Caio F. B. Macedo}
	\email{caiomacedo@ufpa.br}
	\affiliation{Faculdade de F\'{i}sica, Campus Salin\'{o}polis, Universidade Federal do Par\'{a}, 68721-000, Salin\'{o}polis, Par\'{a}, Brazil}
    \affiliation{
		Programa de P\'{o}s-Gradua\c{c}\~{a}o em F\'{i}sica, Universidade Federal do Par\'{a}, 66075-110, Bel\'{e}m, PA, Brazil
	}

 \author{Manuel E. Rodrigues}
\email{esialg@gmail.com}
\affiliation{Faculdade de Ci\^{e}ncias Exatas e Tecnologia,
Universidade Federal do Par\'{a}\\
Campus Universit\'{a}rio de Abaetetuba, 68440-000, Abaetetuba, Par\'{a}, Brazil}
\affiliation{
		Programa de P\'{o}s-Gradua\c{c}\~{a}o em F\'{i}sica, Universidade Federal do Par\'{a}, 66075-110, Bel\'{e}m, PA, Brazil
	}

\author{Leandro A. Lessa}
	\email{leandrophys@gmail.com}
	\affiliation{Faculdade de F\'{i}sica, Campus Salin\'{o}polis, Universidade Federal do Par\'{a}, 68721-000, Salin\'{o}polis, Par\'{a}, Brazil}

\author{Diego Rubiera-Garcia}
\email{drubiera@ucm.es}
\affiliation{Departamento de F\'isica Te\'orica and IPARCOS,
	Universidad Complutense de Madrid, E-28040 Madrid, Spain}

	\date{\today}

\begin{abstract}

Static, spherically symmetric matter distributions around black holes are commonly modeled as effective anisotropic fluids with a prescribed density profile. We investigate under which conditions such a distribution can emerge from an inner vacuum region bounded by a radius $r_\inn$ outside the event horizon, with density and pressures vanishing at the boundary. We show that a perfect fluid with nonnegative density and pressure cannot satisfy these conditions, so that pressure anisotropy is required. Guided by the near-boundary equilibrium equations, we propose a quasi-local anisotropy equation of state, $q-p=\xi\rho m/(r-2m)$, which reduces to the Einstein cluster for $\xi=1/2$ and supports a positive radial pressure for $\xi>1/2$. The dominant energy condition near the boundary requires $r_\inn\geq(\xi+2)M_\bh$, and the same bound follows from a necessary condition for subluminal sound speeds under a homogeneous-perturbation prescription. In the Einstein-cluster case, we propose an everywhere regular expression for the tangential sound speed. This speed becomes superluminal at a compactness slightly below the threshold for the emergence of new light rings. We also show that the configurations are potentially unstable against cracking. The same equation of state reproduces a known family of exact uniform-density anisotropic stars interpolating between the Schwarzschild interior and the Florides solutions. Finally, at large radii, solutions with $\xi>1/2$ are unavoidably attracted to a pressure-dominated branch that violates the dominant energy condition and spoils asymptotic flatness; a radially varying anisotropy can reconcile the inner and outer boundary conditions only if the transition width is fine-tuned.
\end{abstract}
\maketitle

\section{Introduction}\label{sec:introduction}

Isolated, stationary black holes in vacuum general relativity are
remarkably simple: under the assumptions of the uniqueness
theorems---four spacetime dimensions, stationarity, asymptotic flatness, and a regular event horizon---an uncharged black hole is described by the Kerr geometry
and characterized entirely by its mass and angular momentum
(see Ref.~\cite{Chrusciel:2012jk} for a review). Astrophysical black holes, however, are
embedded in environments that do not need to satisfy these vacuum
assumptions. Accretion flows~\cite{Abramowicz:2011xu}, including those in active galactic
nuclei~\cite{Davis:2020wea}, and dark matter distributions~\cite{GondoloSilk1999,Sadeghian:2013laa,Cardoso2022,Konoplya:2022hbl} can modify the surrounding
geometry and affect electromagnetic and gravitational-wave
observables, even when the environmental matter interacts with
the source only gravitationally~\cite{Barausse:2014pra,Barausse:2014tra,Kavanagh:2020cfn}.
Additional departures from Kerr geometry can arise from
nontrivial field configurations or modifications of general
relativity~\cite{Herdeiro:2015waa}, which can be tested using different messengers~\cite{Berti:2015itd,Cardoso:2019rvt,Barausse:2020rsu}. Understanding environmental
effects is therefore relevant both to probing the matter surrounding
black holes and to interpreting strong-field tests of gravity~\cite{Barausse:2014tra,Cole:2022yzw}.

A widely used approach to modeling approximately spherical matter
distributions around black holes assumes their stress-energy
tensor to be that of an effective anisotropic fluid, with distinct radial and
tangential pressures~\cite{Cardoso2022,Konoplya:2022hbl,Jusufi:2022jxu,Shen2024,Datta2024,Xiong2025}. In this framework, one specifies a density
profile motivated by galactic models or numerical simulations,
such as the Hernquist~\cite{Hernquist1990} or Navarro--Frenk--White~\cite{Navarro1996,Navarro1997} ones, and determines the remaining variables
from Einstein's equations and an additional constitutive relation; alternatively, the environment can be parametrized directly through its enclosed mass function~\cite{Ghosh:2026fbr}.
The equilibrium equations include the anisotropic
Tolman--Oppenheimer--Volkoff (TOV) equation~\cite{Bowers1974,HerreraSantos1997}, which describes the balance
between gravitational attraction, radial pressure gradients, and
pressure anisotropy. A particularly tractable realization is the
Einstein-cluster model, in which the radial pressure vanishes and
tangential stresses support the distribution
\cite{Einstein1939,BohmerHarko2007,GeralicoPompiRuffini2012,Cardoso2022,Maeda:2024tsg}.
These constructions have enabled studies of black hole imaging~\cite{Xavier:2023exm,Macedo2024},
orbital dynamics~\cite{Igata2023,Fonseca2025}, light rings~\cite{Fonseca2025}, quasinormal modes~\cite{Cardoso2022,Konoplya:2022hbl,Speeney:2024mas}, and
gravitational-wave emission
\cite{Cardoso2022,Figueiredo:2023gas,Cardoso:2022whc,Speeney2022}, which are of interest in order to connect black hole theory and phenomenology in different settings.

An essential ingredient of these models is the prescription for
the matter distribution near the black hole. Density profiles
motivated by galactic scales do not, by themselves, determine
their continuation into the strong-field region. Some relativistic
models extend the distribution down to the event horizon, where
the density vanishes, but violate the dominant energy condition
in its vicinity~\cite{Cardoso2022,Datta2024}.
Alternatively, an inner radius $r_\inn$ can separate the
matter distribution from a vacuum region surrounding the horizon~\cite{Shen2025}.
Its physical interpretation depends on the assumed matter
dynamics. For an Einstein cluster composed of massive particles
on circular geodesics, the existence of timelike orbits and their
stability impose different restrictions, associated with the
light ring and the innermost stable circular orbit, respectively~\cite{GeralicoPompiRuffini2012,Maeda:2024tsg}.
These restrictions need not apply to distributions supported by
more general stresses or containing noncircular particle orbits; for instance, collisionless (Vlasov) matter can form static shells surrounding a Schwarzschild black hole~\cite{Andreasson:2011ng,Jabiri2021}. Similarly, nonrelativistic calculations of collisionless dark
matter spikes place the inner cutoff at four Schwarzschild radii, $r=8M_\bh$~\cite{GondoloSilk1999}, with $M_\bh$ being the mass scale associated with the horizon, whereas fully relativistic calculations around a Schwarzschild black hole yield
$r=4M_\bh$~\cite{Sadeghian:2013laa,Speeney2022}, with spin-dependent corrections around Kerr black holes~\cite{Ferrer:2017xwm}. The location of the inner boundary should therefore be assessed
together with the assumptions underlying the matter model.

Previous work has examined the consistency of these constructions
through energy conditions and effective sound-speed prescriptions~\cite{Datta2024}, and has explicitly investigated variable
inner boundaries~\cite{Shen2025}. The latter reference establishes that, for vanishing-radial-pressure models, the dominant energy condition leads to the
inner-radius bound $r_\inn\geq 5M_\bh/2$.
This energy-condition bound is distinct from, and weaker than, the requirements
for a microscopic interpretation in terms of massive particles
on circular orbits, which require $r_\inn>3M_\bh$ for the innermost particles to move on timelike orbits and $r_\inn\geq 6M_\bh$ for these orbits to be stable. Allowing a nonzero radial pressure
raises a further question: can a static fluid atmosphere be continuously matched to an inner vacuum region while maintaining
nonnegative density and pressures? Addressing this question
requires treating the inner boundary conditions, pressure
anisotropy, and global behavior of the solution consistently.

In this work, we investigate static, spherically symmetric matter
distributions surrounding a central black hole, requiring the
density and both principal pressures to vanish at an inner
boundary $r_\inn>2M_\bh$. We show that a perfect-fluid atmosphere with nonnegative density and pressure
cannot satisfy these conditions: pressure anisotropy is necessary
to support a distribution that emerges from the inner vacuum
region. Anisotropic distributions have been considered in the literature, for instance, for building regular black holes~\cite{Dymnikova:1992ux} and wormholes~\cite{Cataldo:2017ard}, in stellar structure modeling~\cite{HerreraSantos1997,Olmo:2019flu,Raposo2018}, in effective descriptions of boson stars~\cite{Schunck:2003kk,McKeever:2026fxe}, or in black hole imaging~\cite{Kumar:2017tdw}. Motivated by the near-boundary equilibrium equations,
we introduce a quasi-local constitutive relation for the
anisotropy,
$\sigma\equiv q-p=\xi\rho m/(r-2m)$, where $\xi$ is a free dimensionless parameter, $\rho$ is the energy density, $p$ and $q$ are the radial and tangential pressures, and $m$ is the total (black hole plus matter) mass function. This relation recovers the
Einstein-cluster configuration for $\xi=1/2$ and allows positive
radial pressure near the boundary for $\xi>1/2$. We examine the resulting equilibrium solutions and derive
the necessary near-boundary dominant-energy-condition bound
$r_\inn\geq(\xi+2)M_\bh$, which generalizes the Einstein-cluster result of Ref.~\cite{Shen2025}.
We also investigate the pressure response under a specified
perturbation prescription, obtaining necessary conditions for
subluminal effective sound speeds and assessing a local cracking
diagnostic. In the Einstein-cluster case, this prescription yields a tangential sound speed that, unlike the barotropic estimate $q'/\rho'$, is regular everywhere, and becomes superluminal at a compactness slightly smaller than the one required for the appearance of new light rings. As a cross-check, we show that the same equation of state reproduces a known family of exact uniform-density anisotropic stars~\cite{DevGleiser2002} that interpolates between the Schwarzschild interior solution and the Florides solution~\cite{Florides1974}. Finally, we examine the large-radius behavior,
showing that satisfying the inner-boundary constraints does
not ensure global physical admissibility: the nonzero-radial-pressure solutions studied here are attracted to a pressure-dominated asymptotic branch and develop violations of the
dominant energy condition at sufficiently large radii. Reconciling the inner and outer boundary conditions requires a radially varying anisotropy parameter together with a fine-tuned transition region width.
These results identify both the role of anisotropy in supporting
static black hole environments and the limitations of prescribing
their density independently of their stress response.

In the remainder of this paper we proceed as follows. In Sec.~\ref{sec:matterBH} we present the field equations for an anisotropic fluid surrounding a black hole and the density profiles adopted. In Sec.~\ref{sec:model} we derive the inner boundary condition and introduce the anisotropy equation of state. In Sec.~\ref{sec:dissecting} we analyze energy conditions, causality, and cracking, and discuss the uniform-density limit of the model. In Sec.~\ref{sec:asymptotic} we study the large-distance behavior of the solutions and the conditions for their global admissibility. We present our conclusions in Sec.~\ref{sec:conclusion}. Throughout this work we use geometrized units, $G=c=1$.

\section{Matter around black holes}\label{sec:matterBH}

Let us start with a generic spherically symmetric background, given by the following line-element
\begin{equation}
    ds^2=-f(r)dt^2+\frac{dr^2}{h(r)}+r^2d\Omega^2.
    \label{metric}
\end{equation}
Now consider that Einstein's equations are sourced by an anisotropic fluid, whose energy-momentum tensor is given, in covariant form, by
\begin{equation}
    T_{\mu\nu}=(\rho+q)u_\mu u_\nu+(p-q)k_\mu k_\nu+q g_{\mu\nu},
    \label{emt}
\end{equation}
where $u^\mu$ is the (timelike) four-velocity of the fluid, $u_{\mu}u^{\mu}=-1$, and $k^\mu$ is a unit radial (spacelike) four-vector, $k_{\mu}k^{\mu}=+1$, orthogonal to $u^\mu$, $u^{\mu}k_{\mu}=0$. Here $\rho$ denotes the fluid's energy density, $p$ the radial pressure (in the direction of $k^\mu$) and $q$ the tangential pressure (in the directions orthogonal to $k^\mu$).

The relevant components of Einstein's equations in this setting can be written as
\begin{align}
    m'&=4\pi r^2\rho,\label{fieldeqm}\\
    \frac{f'}{f}&=\frac{2(m+4\pi r^3p)}{r(r-2m)},\label{fieldeqf}\\
    p'&=-\frac{f'}{2f}(\rho+p)+\frac{2}{r}(q-p),\label{fieldeqp}
\end{align}
where we have used the mass function $m(r)$ defined through $h(r)=1-2m(r)/r$. Observe that the redshift function $f(r)$ can be eliminated, yielding the anisotropic Tolman-Oppenheimer-Volkoff (TOV) equation~\cite{Bowers1974,HerreraSantos1997}
\begin{equation}
    p'=-\frac{(\rho+p)(m+4\pi r^3 p)}{r(r-2m)}+\frac{2\sigma}{r}\label{tov},
\end{equation}
where $\sigma(r)=q(r)-p(r)$ is the anisotropy measure.

We are ultimately interested in the scenario where there is a central spherical black hole of mass $M_\bh$ surrounded by some matter configuration characterized by the above mentioned fluid variables. The presence of the central black hole is incorporated in our description by assuming the following format of the mass function
\begin{equation}
    m(r)=M_\bh+\mu(r),
\end{equation}
where $\mu(r)$ is the surrounding matter mass function. Our description crucially assumes that there exists an inner boundary for the matter distribution. In other words, there is an inner radius $r_\inn> 2M_\bh$ such that $\mu(r_\inn)=0$, which is initially a free parameter of the model. The adopted strategy for solving the system of equations (\ref{fieldeqm})-(\ref{fieldeqp}) is to provide an observation-based density profile $\rho(r)$ for the matter distribution, which, through Eq.~(\ref{fieldeqm}), also fixes $m(r)$, together with an anisotropy equation of state that connects $\sigma(r),\rho(r)$ and possibly $p(r)$ and $m(r)$ too. Once the system is formally closed, Eq.~(\ref{tov}) can be integrated to obtain the radial pressure profile $p(r)$, which in turn is used to determine the redshift function $f(r)$ through Eq.~(\ref{fieldeqf}). At the end, the spacetime sourced by the specified matter distribution in the equilibrium configuration will be fully determined.

\subsection{Density profile models}

Throughout this work, whenever we choose to make concrete calculations, we will adopt two specific density profiles. The first one is the Hernquist model~\cite{Hernquist1990}, which was originally proposed to reproduce the inner and outer density profiles of elliptical galaxies and which has also been used to model a matter distribution around a spherical black hole, described relativistically as an Einstein cluster~\cite{Einstein1939}, see e.g.\ Refs.~\cite{Cardoso2022,Figueiredo:2023gas,Fonseca2025}. The Hernquist density profile, adapted to include an inner radius $r_\inn$ as in Ref.~\cite{Shen2025}, is given by
\begin{equation}
    \rho_\text{H}(r)=\frac{M_\text{H}}{2\pi}\frac{(1-r_\inn/r)(r_\inn+a)}{r(r+a)^3},
    \label{hernquistdensity}
\end{equation}
where $M_\text{H}$ is the total mass of the matter distribution and $a$ is a characteristic length scale that localizes a change in the asymptotic behavior of the profile. Using Eq.~(\ref{fieldeqm}), we find that the associated mass function is
\begin{equation}
    m_\text{H}(r)=M_\bh+M_\text{H}\left(\frac{r-r_\inn}{r+a}\right)^2.
    \label{hernquistmass}
\end{equation}

The second density profile chosen is the Navarro-Frenk-White (NFW) model~\cite{Navarro1996,Navarro1997}, which was initially proposed to model dark matter halos. The NFW density profile, also incorporating the inner radius $r_\inn$, is given by
\begin{equation}
    \rho_\text{NFW}(r)=\frac{M_\text{NFW}}{4\pi}\frac{(1-r_\inn/r)}{r(r+a)^2},
    \label{nfwdensity}
\end{equation}
and the associated mass function is
\begin{equation}
    m_\text{NFW}(r)=M_\bh+M_\text{NFW}\left[\log\left(\frac{r+a}{r_\inn+a}\right)-\frac{r-r_\inn}{r+a}\right].
    \label{nfwmass}
\end{equation}
Observe that, since the above mass function diverges logarithmically, $M_\text{NFW}$ is not the total mass of the distribution; we nevertheless use it as the characteristic mass scale of the model, as a matter of convenience. It is also useful to define the effective compactness of these configurations to be $C_\text{H}=M_\text{H}/a$ and $C_\text{NFW}=M_\text{NFW}/a$ for the Hernquist and NFW models, respectively. Note that both densities vanish linearly at the inner radius, $\rho(r_\inn)=0$ with $\rho'(r_\inn)>0$, and that both reduce to the original profiles for $r_\inn\to0$.

\begin{figure*}[t!]    \includegraphics[width=.5\textwidth]{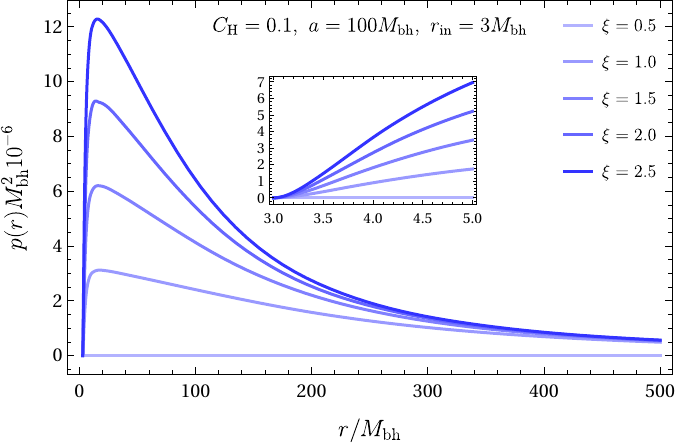}
    \includegraphics[width=.49\textwidth]{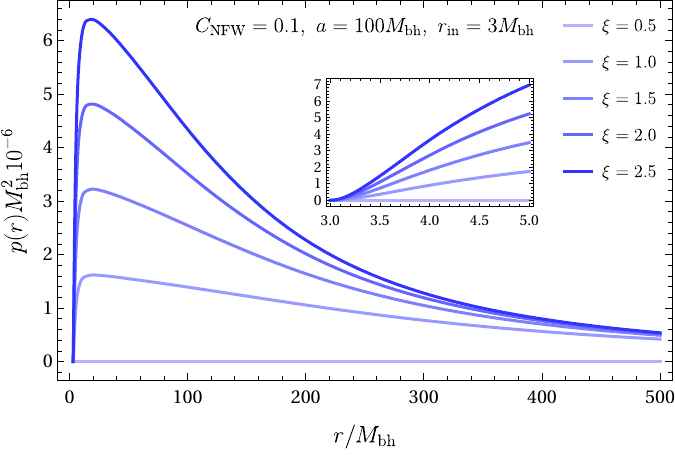}
    \caption{\justifying Radial pressure obtained by numerical integration of the TOV equation~(\ref{tov}) with the EOS~(\ref{eos}) for the Hernquist (left) and NFW (right) density profiles. The density profile parameters were fixed as $C=0.1, \ a=100M_\bh$ and $r_\inn=3M_\bh$ for both models. Various values of the anisotropy parameter $\xi$ are considered. The inset plots display the behavior for small $r$. 
    }
     \label{fig:radialpressure}
\end{figure*}

\section{A proposed model}\label{sec:model}

\subsection{Inner boundary condition}\label{sec:innerBC}

As discussed briefly above, the matter distribution surrounding the black hole must vanish at some inner boundary, defined by the inner radius $r_\inn$, outside the black hole event horizon. In the absence of a thin shell at $r=r_\inn$, the junction conditions \cite{Israel:1966rt} require the continuity of the mass function and of the radial pressure across this surface, i.e., $\mu(r_\inn)=0$ and $p(r_\inn)=0$. We further demand that the energy density and the anisotropy (and hence the tangential pressure) also vanish there, $\rho(r_\inn)=\sigma(r_\inn)=0$. Following this idea, the evaluation of Eq.~(\ref{tov}) at $r_\inn$ implies the vanishing of $p'(r_\inn)$ as well. If we then take one more derivative of Eq.~(\ref{tov}) and evaluate it at $r_\inn$ we find that
\begin{equation}
    p''(r_\inn)=\frac{2\sigma'(r_\inn)}{r_\inn}-\frac{\rho'(r_\inn)M_\bh}{r_\inn(r_\inn-2M_\bh)}.
    \label{seconderivative}
\end{equation}
Since we are not allowing negative pressures in this context, the above second derivative cannot be negative. This imposes the following condition
\begin{equation}
    \sigma'(r_\inn)\geq\frac{\rho'(r_\inn) M_\bh}{2(r_\inn-2M_\bh)}.
    \label{anisocondition}
\end{equation}
In other words, the only possibility to incorporate an inner radius at which all of the matter variables vanish is to allow for a sufficiently positive anisotropy gradient at $r_\inn$, such that the condition (\ref{anisocondition}) is satisfied. This means, in particular, that one cannot construct such a configuration with a perfect fluid.

In fact, the perfect-fluid no-go result holds globally, and does not rely on the assumptions on $\rho$. For $\sigma=0$, Eq.~(\ref{tov}) gives $p'=-(\rho+p)(m+4\pi r^3p)/[r(r-2m)]\leq0$ wherever $\rho\geq0$, $p\geq0$, and $r>2m$. Hence a perfect fluid with $p(r_\inn)=0$ cannot develop a positive pressure outside $r_\inn$: requiring $p\geq0$ forces $p\equiv0$, and Eq.~(\ref{tov}) then implies $\rho m=0$, i.e., $\rho\equiv0$. This is the relativistic counterpart of the elementary hydrostatic statement that the pressure of an isotropic fluid must decrease outward, so that a static isotropic atmosphere cannot have a free inner surface. Tangential stresses provide the simplest way to evade this conclusion (see also Ref.~\cite{Herrera2020} for the instability of the isotropic pressure condition in dynamical settings).

\subsection{Anisotropy equation of state}

The form of the condition (\ref{anisocondition}) suggests the following anisotropy equation of state (EOS):
\begin{equation}
    \sigma(r)=\xi\frac{\rho(r)m(r)}{r-2m(r)},
    \label{eos}
\end{equation}
where $\xi$ is a dimensionless parameter. This EOS is quasi-local, in the sense that it depends on the local energy density and on the quasi-local compactness $2m/r$~\cite{Horvat2011,Doneva:2012rd,Silva:2014fca,Raposo2018}. As shown in Appendix~\ref{appendA}, no smooth purely local closure $\sigma = F(\rho,p)$ can simultaneously satisfy the inner-boundary
and asymptotic positivity conditions. Eq. (\ref{eos}) can be viewed as the low-pressure ($p\ll\rho$) form of the class of anisotropy prescriptions in which $\sigma$ follows the gravitational term of the TOV equation, $\sigma\propto(\rho+p)(m+4\pi r^3p)/(r-2m)$, which for constant density reduces to the Bowers--Liang ansatz~\cite{Bowers1974} (see also the heuristic procedure of Ref.~\cite{Cosenza1981}). Inserting Eq.~(\ref{eos}) into Eq.~(\ref{seconderivative}), we obtain
\begin{equation}
    p''(r_\inn)=(2\xi-1)\frac{\rho'(r_\inn)M_\bh}{r_\inn(r_\inn-2M_\bh)},
    \label{seconderivativeEOS}
\end{equation}
so that, for $\rho'(r_\inn)>0$, the condition (\ref{anisocondition}) is equivalent to $\xi\geq 1/2$. Observe that this EOS can be thought of as a generalization of the Einstein cluster model: if $\xi=1/2$, the source term of the TOV equation cancels exactly and Eq.~(\ref{tov}) becomes homogeneous in $p$ [see Eq.~(\ref{riccati}) below], so that the boundary condition $p(r_\inn)=0$ implies, by uniqueness of solutions, an identically zero radial pressure profile; Eq.~(\ref{eos}) then reduces to the Einstein-cluster relation for the tangential pressure [cf.\ Eq.~(\ref{ec}) below]. In other words, the Einstein cluster represents the limiting configuration within this EOS for which the anisotropy condition above is marginally fulfilled. Furthermore, the EOS given in (\ref{eos}) describes a fluid whose anisotropy favors the tangential pressure close to the black hole, but goes to zero faster than the energy density $\rho(r)$ in the far away region, yielding an approximately isotropic fluid at large distances from the black hole.

In Fig.~\ref{fig:radialpressure}, we plotted the radial pressure $p(r)$ obtained by numerical integration of the TOV equation (\ref{tov}), using the anisotropy EOS (\ref{eos}), for both the Hernquist and NFW density profile models. We fixed the density profile parameters, namely $C$, $a$ and $r_\inn$, and varied only the anisotropy parameter $\xi$. The plots show that, as $\xi$ increases, the peak of the radial pressure profile increases with it. This behavior is expected since $\xi$ is directly related to $p''(r_\inn)$, as expressed by Eq.~(\ref{seconderivativeEOS}). Observe that the anisotropy parameter value $\xi=1/2$ produces the Einstein cluster configuration $(p\equiv 0)$, as argued before. The inset plots of Fig.~\ref{fig:radialpressure} show that the first derivative of $p(r)$ indeed vanishes at the inner radius.

\section{Dissecting the model}\label{sec:dissecting}

\subsection{Energy conditions}\label{sec:EC}

After the density profile is fixed, the model proposed in this work has two free parameters: the inner radius $r_\inn$ and the anisotropy EOS parameter $\xi$. One possible way to restrict these parameters is to impose the validity of energy conditions, as was done previously for the Einstein cluster~\cite{Shen2025}. Since we are assuming that $\rho$, $p$ and $q$ are everywhere non-negative, the null energy condition, i.e., $\rho+p\geq0$ and $\rho+q\geq0$, the weak energy condition, i.e., $\rho\geq0, \ \rho+p\geq0$ and $\rho+q\geq0$, and the strong energy condition, i.e.,  $\rho+p+2q\geq0,\ \rho+p\geq0$ and $\rho+q\geq0$, are automatically satisfied~\cite{Wald1984}. On the other hand, the dominant energy condition (DEC) actually restricts the model, since it requires that
\begin{equation}
    \rho\geq0,\quad\rho\geq p\quad\text{and}\quad \rho\geq q.
    \label{dec}
\end{equation}

\begin{figure*}[t!]
    \includegraphics[width=.49\textwidth]{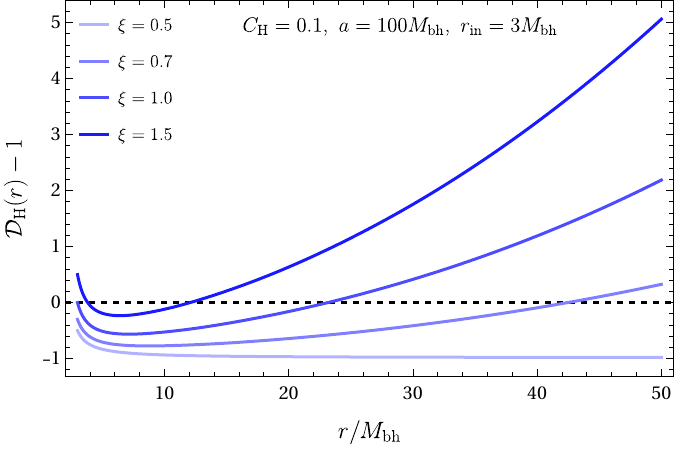}
    \includegraphics[width=.49\textwidth]{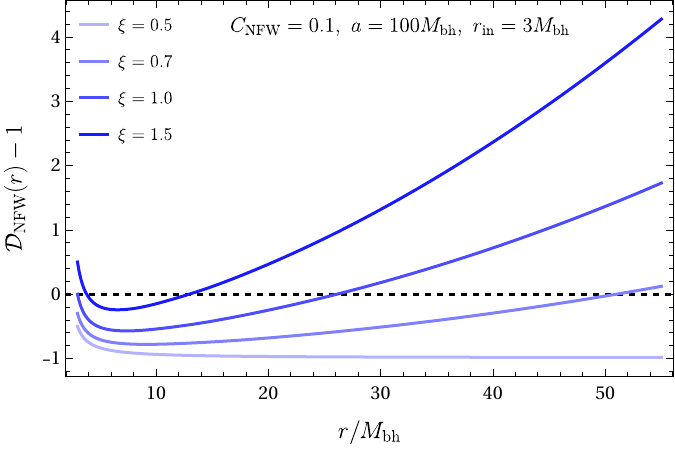}
    \caption{\justifying Plots of $\mathcal{D}(r)-1$ obtained by numerical integration for the Hernquist (left) and NFW (right) density profiles. The density profile parameters were fixed as $C=0.1,\ a=100M_\bh$ and $r_\inn=3M_\bh$ for both models. Various values of the anisotropy parameter $\xi$ are considered. The DEC violation limit $\mathcal{D}(r)=1$ is represented by the black dashed line.}
     \label{fig:DEC}
\end{figure*}

Recalling that the anisotropy EOS (\ref{eos}) implies that $q(r)$ is always larger than $p(r)$, for the anisotropic matter to satisfy the DEC we only need to impose $\rho\geq q$. Using (\ref{eos}) once again, we find that this condition can be written as
\begin{equation}
    \mathcal{D}(r)\equiv\frac{q}{\rho}=\frac{p}{\rho}+\xi\frac{m}{r-2m}\leq1,
    \label{decfunction}
\end{equation}
where we have defined the function $\mathcal{D}(r)$ for convenience. Since we intend to find a constraint involving $r_\inn$, let us investigate the DEC in the vicinity of the inner boundary by expanding $\mathcal{D}(r)$ in powers of $x\equiv r/r_\inn-1$. We arrive at
\begin{widetext}
\begin{equation}
    \mathcal{D}(r)=\frac{\xi}{\nu-2}-\frac{4\xi+\nu-2}{2(\nu-2)^2}\,x+\left[\frac{\xi\nu^2}{(\nu-2)^3}-\frac{5(2\xi-1)-12\pi\xi\nu^4\rho_1M_\bh^2}{6(\nu-2)^2}-\frac23\left(\frac{2\xi-1}{\nu-2}\right)\left(1+\frac{\rho_2}{4\rho_1}\right)\right]x^2+\mathcal{O}(x^3)\leq1,
    \label{decexpansion}
\end{equation}
\end{widetext}
where $\nu=r_\inn/M_\bh$, $\rho_1=r_\inn\rho'(r_\inn)$ and $\rho_2=r_\inn^2\rho''(r_\inn)/2$. Interestingly, the information about the density profile is not present in the first two terms of the expansion, which makes them general for this anisotropy model. The zeroth-order term shows that, in order for the DEC to be satisfied at the inner boundary, $r_\inn$ must obey
\begin{equation}
    r_\inn\geq (\xi+2)M_\bh,
    \label{dec2}
\end{equation}
which recovers the result from Ref.~\cite{Shen2025} in the Einstein cluster case, i.e., when $\xi=1/2$. Moreover, since the first-order coefficient of the expansion (\ref{decexpansion}) is negative for any $\nu>2$ and $\xi>1/2$, $\mathcal{D}(r)$ decreases away from $r_\inn$, so that the condition (\ref{dec2}) is both necessary and sufficient for the DEC to hold in a neighborhood of the inner boundary, including the marginal case $r_\inn=(\xi+2)M_\bh$.

In Fig.~\ref{fig:DEC}, we plotted the DEC function $\mathcal{D}(r)$, also obtained by numerical integration of the TOV equation for both density profile models, together with a horizontal black dashed line representing the DEC violation boundary. The density profile parameters used were the same from Fig.~\ref{fig:radialpressure}. According to Eq.~(\ref{dec2}), an inner radius of $r_\inn=3M_\bh$ implies that the anisotropy parameter $\xi$ must not exceed unity, a restriction verified in the inner region of the plots.

Moreover, Fig.~\ref{fig:DEC} explicitly shows that restriction (\ref{dec2}) guarantees the validity of the DEC only close to the black hole, as expected. Indeed, with the exception of the $\xi=1/2$ marginal case, where the radial pressure vanishes everywhere, every $\xi\geq 1/2$ parameter value produces a matter configuration that eventually violates the DEC at large distances (e.g., at $r\approx42M_\bh$ and $r\approx51M_\bh$ for $\xi=0.7$ in the Hernquist and NFW cases, respectively). In this sense, the $\xi$ parameter determines only the location of the DEC violation. This feature of the model is a consequence of the asymptotic behavior of the radial pressure, which we analyze in Sec.~\ref{sec:asymptotic}.

\subsection{Causality}\label{sec:causality}

Another way to restrict the free parameters while also making the model more realistic is to impose that the matter distribution does not violate causality. In other words, we would like to ensure that the limit for the speed of sound throughout the medium is the speed of light. Since we are describing the matter as an anisotropic fluid, we need to introduce two different sound speeds: $c_r$ for the radial direction and $c_t$ for the tangential directions~\cite{HerreraSantos1997,Abreu2007}. We define them as describing the linear response of pressure fields as the density is perturbed
\begin{equation} \label{eq:pert}
    \delta p=c_r^2 \delta\rho\quad\text{and}\quad\delta q=c_t^2 \delta\rho.
\end{equation}
Now we can express the causality requirement, together with the reality of the sound speeds, as
\begin{equation} \label{eq:cr}
    0\leq c_r^2\leq1\quad\text{and}\quad 0\leq c_t^2\leq1.
\end{equation}

The non-barotropic nature of the EOS (\ref{eos}) suggests that, in order to make a complete description of the model under perturbations, we need to assume not only density perturbations $\delta\rho$, but also mass function perturbations $\delta m$. Therefore the total perturbation $\delta\sigma$ for the anisotropy function is
\begin{equation}
    \delta\sigma=\frac{\partial\sigma}{\partial\rho}\delta\rho+\frac{\partial\sigma}{\partial m}\delta m.
\end{equation}
As a simple prescription, we assume that $\delta\rho$ is spatially homogeneous, the mass perturbation can then be written as $\delta m=(4\pi/3)(r^3-r_\inn^3)\delta\rho$ simply by integrating Eq.~(\ref{fieldeqm}) from $r_\inn$ to $r$. Hence the anisotropy perturbation is given by
\begin{equation}
    \delta\sigma=\Sigma(r)\delta\rho,\quad\Sigma(r)=\frac{\xi}{r-2m}\left[m+\frac{4\pi\rho}{3}\left(\frac{r^3-r_\inn^3}{1-2m/r}\right)\right].
    \label{anisopert}
\end{equation}

Since $\delta\sigma=\delta q-\delta p$, by joining the definitions of the sound speeds of (\ref{eq:pert}) with Eq.~(\ref{anisopert}) we arrive at
\begin{equation}
    \Sigma(r)=c_t^2-c_r^2.
\end{equation}
Now, the fact that $\Sigma(r)$ is always positive, together with the causality requirement (\ref{eq:cr}) for $c_r$ and $c_t$, implies that a necessary condition for causality is
\begin{equation}
    \Sigma(r)\leq1.
    \label{causalitycondition}
\end{equation}
Observe that the above condition is a necessary but not sufficient one. In other words, if this condition is violated then causality is broken, but there is no guarantee that causality is preserved if the condition holds. If we assume that $\Sigma(r)$ takes its maximum value at $r_\inn$, which, as we will discuss, is true for astrophysically relevant scenarios, the causality condition (\ref{causalitycondition}) is equivalent to
\begin{equation}
    \Sigma(r_\inn)=\xi\frac{M_\bh}{r_\inn-2M_\bh}\leq1,
\end{equation}
which implies exactly the same restriction we found in the DEC analysis, given in (\ref{dec2}). We stress that the DEC and the subluminality of sound speeds are distinct
physical requirements: while the DEC ensures that the energy-momentum flux
measured by any timelike observer is non-spacelike, subluminal sound speeds
govern the propagation of linear perturbations. The coincidence of the
near-boundary bounds in Eqs.~(\ref{dec2}) and (\ref{causalitycondition})
arises because both are controlled by the ratio $\sigma/\rho$ at $r_\inn$
under our homogeneous-perturbation assumption.

\subsubsection{Einstein cluster sound speed}

Although the function $\Sigma(r)$ controls only the difference $c_t^2-c_r^2$, in the particular case of the Einstein cluster, where $\xi=1/2$ and there is no radial pressure, $\Sigma(r)$ completely determines the tangential sound speed throughout the medium. We find that
\begin{equation}
    \left.c_t^2\right|_\text{EC}=\Sigma_\text{EC}(r)=\frac{1}{r-2m}\left[\frac{m}{2}+\frac{2\pi\rho}{3}\left(\frac{r^3-r_\inn^3}{1-2m/r}\right)\right].
    \label{soundspeedEC}
\end{equation}
Naturally, the above result can also be obtained by applying this reasoning directly to the field equations that determine the Einstein cluster model, in particular the one that relates $q$ and $\rho$. As a reminder, in the Einstein cluster scenario the TOV equation (\ref{tov}) simplifies to~\cite{Cardoso2022}
\begin{equation}
    q(r)=\frac12\frac{\rho(r)m(r)}{r-2m(r)},
    \label{ec}
\end{equation}
which can also be thought of as the anisotropy EOS (\ref{eos}) in the same particular case.

Observe that the approach used to arrive at Eq.~(\ref{soundspeedEC}) crucially avoids the issue associated with describing the tangential sound speed as simply $c_t^2=q'/\rho'$, with $q$ given by Eq.~(\ref{ec}). Although it is simpler, this expression leads to a divergence of $c_t^2$ at the maximum point of the density profile, as discussed in Ref.~\cite{Datta2024}. Additionally, the simpler expression assumes that the tangential pressure $q$ depends only on the density $\rho$, i.e. a barotropic EOS, ignoring the non-local dependence on the mass function $m$.

\begin{figure*}[t!]
    \includegraphics[width=.49\textwidth]{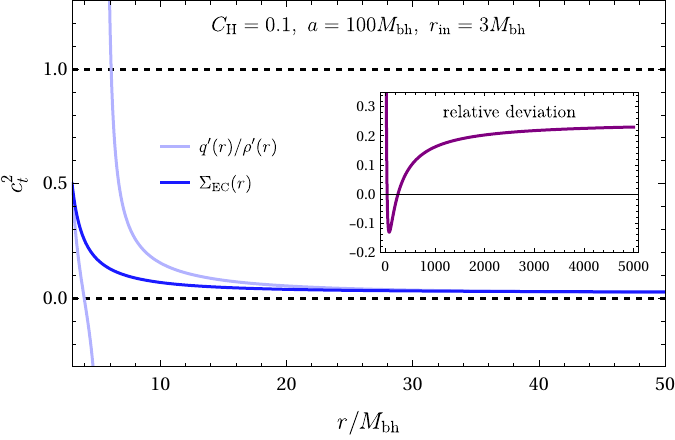}
    \includegraphics[width=.49\textwidth]{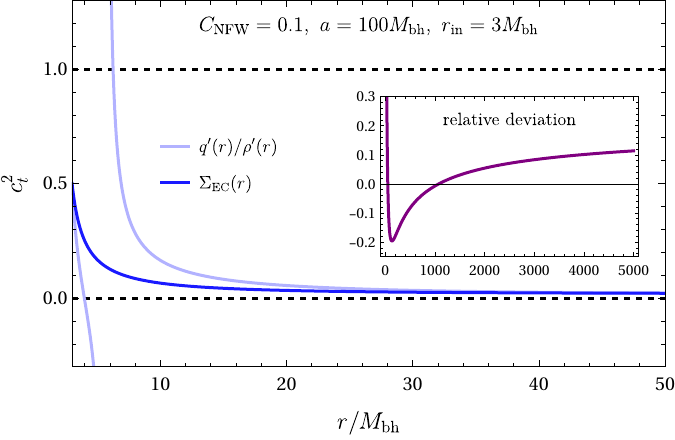}
    \caption{\justifying Comparison of the two expressions for the tangential sound speed in the Einstein cluster scenario for the Hernquist (left) and NFW (right) models, with $C=0.1$, $a=100M_\bh$ and $r_\inn=3M_\bh$. The inset plots show the relative deviation between the expressions far away from the BH.}
    \label{fig:causality_comparison}
\end{figure*}

\begin{figure*}[t]
    \includegraphics[width=.49\textwidth]{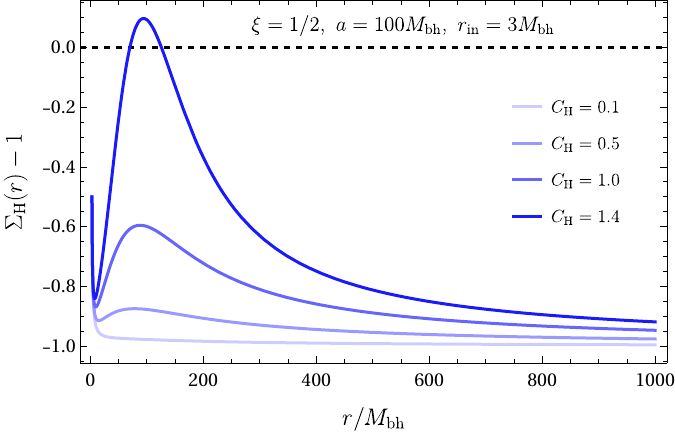}
    \includegraphics[width=.49\textwidth]{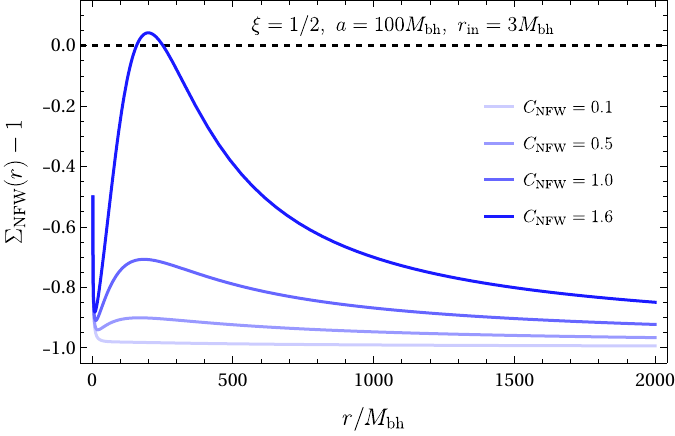}
    \caption{\justifying Plots of $\Sigma(r)-1$ in the Einstein cluster case ($\xi=1/2$) for the Hernquist (left) and NFW (right) density profiles. The density profile parameters were fixed as $a=100M_\bh$ and $r_\inn=3M_\bh$ for both models. Various values of the effective compactness $C=M/a$ are considered. The causality violation limit $\Sigma(r)=1$ is represented by the black dashed line.}
     \label{fig:causality}
\end{figure*}

In Fig.~\ref{fig:causality_comparison}, we plotted the two expressions for $c_t^2$ in the Einstein cluster scenario for both density profile models that we are considering in this work. We see clearly that the simpler expression $q'/\rho'$, plotted in lighter blue, diverges in the vicinity of the black hole, and also becomes negative in the closest region, hence violating causality dramatically. In contrast, the expression of Eq.~(\ref{soundspeedEC}) assumes its maximum value at $r_\inn$, and is perfectly well-behaved throughout the entire space. We also plotted the relative deviation $(q'/\rho'-\Sigma_\text{EC})/\Sigma_\text{EC}$ in order to show explicitly that the curves do not exactly meet at spatial infinity. In fact, using simple asymptotic or numerical techniques we can show that the ratio between these expressions at infinity is
\begin{equation}
    \lim_{r\to\infty}\frac{\Sigma_\text{EC}}{q'/\rho'}=
    \begin{cases}
        4/5 \quad\text{Hernquist}\\
        3/4 \quad\text{NFW}
    \end{cases}.
\end{equation}

\subsubsection{Ultracompact configurations}

Let us now come back to our assumption that $\Sigma(r)$ takes its maximum value at the inner radius $r_\inn$. For the profiles considered here, $\Sigma(r)$ decreases monotonically away from $r_\inn$ when $C\ll1$, while for larger compactness a secondary maximum develops at $r\sim a$ (Hernquist) or $r\sim2a$ (NFW), where most of the mass of the distribution is located. From Eq.~(\ref{anisopert}), this secondary maximum can only exceed $\Sigma(r_\inn)$ if $r-2m(r)$ becomes small enough in that region. Interestingly, this is precisely the scenario where these systems are in the so-called ultracompact configurations~\cite{Fonseca2025}. The astrophysically relevant context in which these density profile models were originally meant to apply is characterized by $C\ll 1$, where $C=M/a$ is the effective compactness. When $C$ assumes values of order unity, interesting structures such as new marginally stable orbits, new light rings and secondary horizons can emerge~\cite{Fonseca2025}, features that have important phenomenological implications, see e.g.~\cite{Huang:2023yqd,Rosa:2023qcv}. Since a high compactness makes the mass function $m(r)$ grow faster, see Eqs.~(\ref{hernquistmass}) and (\ref{nfwmass}), the denominator $r-2m(r)$ can get close to zero in some region, which in turn may produce a causality violation.

In Fig.~\ref{fig:causality}, we plotted $\Sigma_\text{EC}(r)$ for both density profile models in question. Observe that, as the compactness value grows, a region of increasing sound speed begins to form. The causality violation limit, represented by the black dashed line, is eventually crossed. Upon closer numerical inspection, we find the threshold compactness values for causality violation and compare them with those for light ring emergence in both density profile models. In Table~\ref{table:compactness}, we present both sets of thresholds for the parameters of Fig.~\ref{fig:causality}, namely $a=100M_\bh$ and $r_\inn=3M_\bh$, as well as their limiting values as $a/M_\bh\to\infty$. The light ring thresholds are slightly higher than their causality counterparts, and both sets of thresholds decrease as $a/M_\bh$ grows, in agreement with the light ring thresholds reported in Ref.~\cite{Fonseca2025}. Moreover, the peak region is centered at roughly $r\approx a$ for Hernquist and $r\approx 2a$ for NFW, which is also where the new light rings emerge~\cite{Fonseca2025}. Another interesting comparison to make is with the causality thresholds produced by the barotropic sound speed expression $c^2_t=q'/\rho'$, which are also presented in Table~\ref{table:compactness}. To clarify, the barotropic threshold is characterizing a causality violation in addition to the unavoidable one at the peak of $\rho$. These values are substantially higher than the light ring emergence thresholds, which is another indication that this barotropic expression is not the best one to describe the sound speed in the Einstein cluster model.

\begin{table}[t!]
\centering
\setlength{\tabcolsep}{5pt}
\begin{tabular}{c|c c|c c c}
\hline\hline
 & \multicolumn{2}{c|}{$a/M_\bh=100$} & \multicolumn{3}{c}{$a/M_\bh\to\infty$} \\
Model & $C^\text{causal}$ & $C^\text{LR}$ & $C^\text{causal}$ & $C^\text{LR}$ & $C^\text{causal}_{\rm baro}$ \\
\hline
Hernquist & 1.368 & 1.373 & 1.328 & 1.333 & 1.562 \\
NFW & 1.583 & 1.588 & 1.537 & 1.542 & 1.812 \\
\hline\hline
\end{tabular}
\caption{\justifying Approximate threshold compactness values for causality violation and light ring emergence for both density models of interest, with $r_\inn=3M_\bh$. The last column shows the limiting causality thresholds at the outer maximum of the barotropic expression $q'/\rho'$.}
\label{table:compactness}
\end{table}

We conclude that causality violation and  light ring emergence are closely related in the Einstein cluster description. Nevertheless, causality violation occurs in slightly less compact configurations than light ring emergence, indicating that, with the considerations and constraints above, light ring emergence is protected by the causality principle. Naturally, the analysis of causality violation in the ultracompact regime can also be made for any $\xi>1/2$ value, but it is clear from Eq.~(\ref{anisopert}) that this would only change the scale of $\Sigma(r)$, thereby lowering the threshold compactness. However, the comparison with light ring emergence in the $\xi>1/2$ case is not as straightforward, since the inclusion of the radial pressure modifies the light ring equation. The generality of the statement $C^\text{causal}<C^\text{LR}$ is still unclear, and will be investigated in a future work. 

\subsection{Cracking}

The last physical criterion we will attempt to impose upon our model is gravitational cracking~\cite{Herrera1992,DiPrisco1994,HerreraSantos1997,Abreu2007}. The cracking phenomenon occurs when, after a departure from equilibrium, the induced radial force can change its sign at a certain radius inside the spherical matter distribution. In other words, if the system is perturbed from equilibrium and there is a tendency to collapse in an inner region but a tendency to expand in an outer region, we say there is cracking. It is important to emphasize that the occurrence of cracking indicates only a tendency of instability of the system, while a complete stability analysis requires a dynamical study, either of linear (e.g., radial) perturbations~\cite{BohmerHarko2007,Horvat2011} or of the full nonlinear evolution of the field equations. Note that this is a different type of instability than the light-ring one of ultra-compact objects \cite{Cunha:2022gde}.

Following Ref.~\cite{Abreu2007}, regions in which the perturbations of the density and of the anisotropy have the same sign, $\delta\sigma/\delta\rho = c_t^2-c_r^2>0$, are potentially unstable, since there the perturbed radial force can change sign, whereas configurations with $\delta\sigma/\delta\rho\leq0$ everywhere are potentially stable. Therefore, if we are assuming perturbations of both $\rho$ and $\sigma$ and we want the system to be free from cracking, we need
\begin{equation}
    \frac{\delta\sigma}{\delta\rho}\leq0.
    \label{nocracking}
\end{equation}
Observe that, using Eq.~(\ref{anisopert}), the above no-cracking condition in the context of our model can be written as
\begin{equation}
    \Sigma(r)\leq0,
\end{equation}
which cannot be satisfied for any density profile model in this setting (with constant $\xi>0$). We conclude that, under the perturbation prescription of Sec.~\ref{sec:causality}, our model is suffering from cracking in the sense of Ref.~\cite{Abreu2007}, but whether or not it is actually unstable remains unclear. 

\subsection{Uniform density model}

\begin{figure*}[t]
    \includegraphics[width=.49\textwidth]{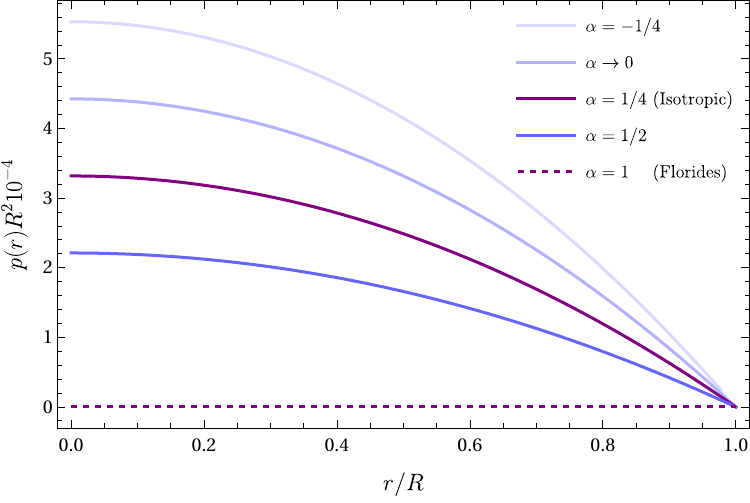}
    \includegraphics[width=.5\textwidth]{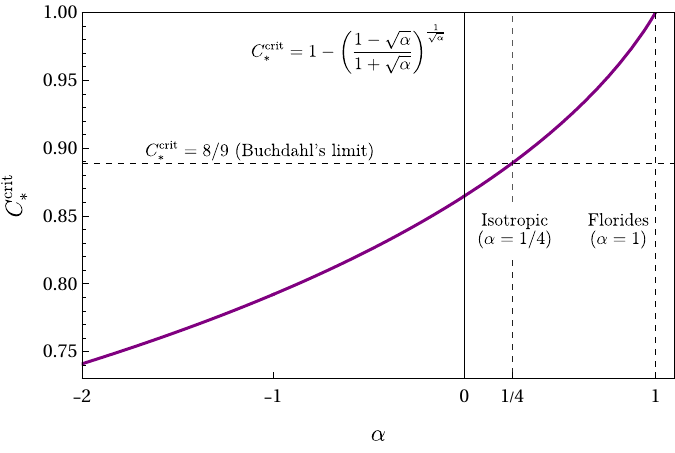}
    \caption{\justifying On the left we plotted the radial pressure inside the uniform density star model given by Eq.~(\ref{exactsol}) for various values of $\alpha$ but with a fixed compactness of $C_*=0.1$. On the right we plotted the critical compactness of Eq.~(\ref{criticalcompactness}) as a function of $\alpha$.}
     \label{fig:star}
\end{figure*}

Interestingly, the anisotropy EOS (\ref{eos}) reproduces a known exact solution for the uniform density stellar model. If we consider the anisotropic TOV equation (\ref{tov}) with a constant density $\rho_0$ and no central black hole, which implies a mass function of the form $m(r)=(4/3)\pi\rho_0 r^3$, we obtain the following analytical solution for the radial pressure
\begin{align}
    p(r)=\frac{(2\rho_0/3)(1-\alpha)\left[\left(1-C_*\frac{r^2}{R^2}\right)^{\sqrt{\alpha}}-\left(1-C_*\right)^{\sqrt{\alpha}}\right]}{(1+\sqrt{\alpha})\left(1-C_*\right)^{\sqrt{\alpha}}-(1-\sqrt{\alpha})\left(1-C_*\frac{r^2}{R^2}\right)^{\sqrt{\alpha}}},\label{exactsol}
\end{align}
where $C_*=2M/R$ is the star compactness (defined, following the stellar-structure convention, with a factor of $2$ relative to the effective compactness $C$ of the halo models) and $\alpha=(6\xi+1)/4$. As usual, the radius and the mass of the star are defined by $p(R)=0$ and $m(R)=M$. This exact solution matches the one found in case I.1 of Ref.~\cite{DevGleiser2002} by making the identification $\alpha\to A^2/4$ and $\xi\to 3k/2$.

Equation (\ref{exactsol}) represents a family of anisotropic spherical self-gravitating objects parameterized by $\alpha$. This solution recovers the well-known isotropic case (the Schwarzschild interior solution) by setting $\xi=0$ or $\alpha=1/4$, and the Einstein cluster, or equivalently the Florides solution~\cite{Florides1974}, by setting $\xi=1/2$ or $\alpha=1$. These special cases are parametrically connected by $\alpha$ in the interval $1/4<\alpha<1$, where $\xi$ is positive and thus the anisotropy is resisting the gravitational attraction, allowing for more compact stars. Additionally, this solution can also describe stellar configurations in which the anisotropy helps the gravitational attraction, yielding less compact stars. This branch of solutions is represented by $\xi<0$ or $\alpha<1/4$, including negative values of $\alpha$. The requirement of non-singularity of the central pressure $p(0)$ yields the following upper bound for the compactness $C_*$
\begin{equation}
    C_*<1-\left(\frac{1-\sqrt{\alpha}}{1+\sqrt{\alpha}}\right)^{\frac{1}{\sqrt{\alpha}}},
    \label{criticalcompactness}
\end{equation}
which reproduces Buchdahl's limit $C_*<8/9$~\cite{Buchdahl1959} in the isotropic case and assumes its maximum value $C_*<1$ in the Florides case, where the compactness can be arbitrarily close to that of a black hole. These results are consistent with the general Buchdahl-type bounds for anisotropic matter~\cite{GuvenOMurchadha1999,Andreasson2008,KarageorgisStalker2008}. Finally, observe that both Eqs.~(\ref{exactsol}) and (\ref{criticalcompactness}) are consistent with negative $\alpha$ values, yielding real-valued results, as was shown in Ref.~\cite{DevGleiser2002}.

In the left panel of Fig.~\ref{fig:star}, we plotted the solution given in Eq.~(\ref{exactsol}) for a compactness of $C_*=0.1$ and for various values of the $\alpha$ parameter, highlighting the special isotropic and Florides cases with dashed lines. We also included the solution in the limiting case $\alpha\to0$, which continuously connects the solutions with positive $\alpha$ values to solutions with negative $\alpha$ values. In the right panel of Fig.~\ref{fig:star}, we plotted the critical compactness defined by Eq.~(\ref{criticalcompactness}) as a function of $\alpha$, marking the isotropic and Florides cases with vertical dashed lines and the Buchdahl's limit with a horizontal dashed line.

\section{Asymptotic behavior and global admissibility}\label{sec:asymptotic}

\begin{figure*}[t]
    \includegraphics[width=.49\textwidth]{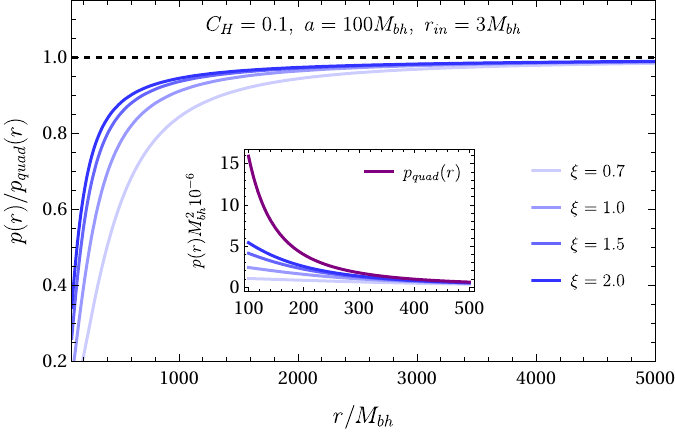}
    \includegraphics[width=.49\textwidth]{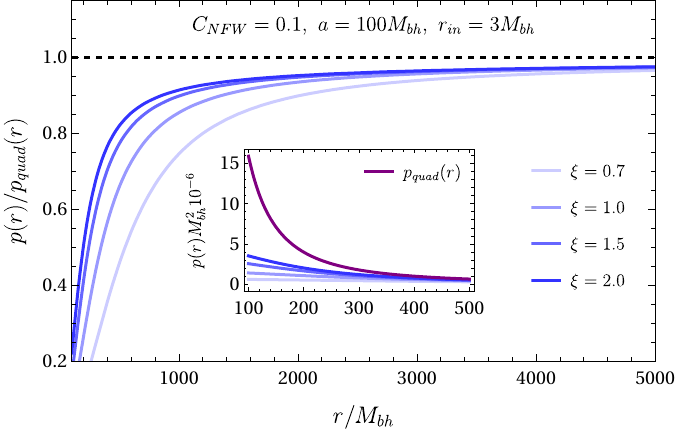}
    \caption{\justifying Comparing the quadratic branch asymptotic expansion $p_\text{quad}$ with the numerical TOV solutions for the Hernquist (left) and NFW (right) models, with $C=0.1$, $a=100M_\bh$ and $r_\inn=3M_\bh$. The main plots show the ratio $p/p_\text{quad}$ while the inset plots show the direct comparison.}
    \label{fig:quadratic_branch}
\end{figure*}

\subsection{Asymptotic branches}

In general, exact analytical solutions of the anisotropic TOV equation (\ref{tov}) with the EOS (\ref{eos}) are very difficult to find. Nevertheless, we can attempt to approximate a solution in some region aiming to characterize its behavior. In this section we are interested in applying approximation techniques in order to better understand the DEC violation at large distances shown in Fig.~\ref{fig:DEC}, as well as to determine if it is possible to build an asymptotically flat spacetime in the context of our model.

Arguably, the most natural approach to approximate a solution to the TOV equation at large distances is to write a Taylor or Frobenius series around $r=\infty$, i.e., in powers of $1/r$. However, we show in Appendix~\ref{appendB} that this is not possible for the NFW model, since in that case $r=\infty$ is not a regular singular point of the TOV equation. In the face of this, and in favor of making a unified analysis for both models, we chose to employ asymptotic techniques to estimate the behavior of the solutions at large distances.

Before we begin, let us recall the meaning of some asymptotic relations. If we say that two functions $f(x)$ and $g(x)$ are \textit{asymptotic} to each other as $x$ tends to $x_0$, or in notation form $f \sim g, \ x\to x_0$, we mean that $\lim_{x\to x_0}f/g=1$. On the other hand, if we say that $f(x)$ is \textit{much smaller than} $g(x)$ as $x$ tends to $x_0$, or $f\ll g$, $x\to x_0$, we mean that $\lim_{x\to x_0}f/g=0$~\cite{Bender1999}. Since every asymptotic relation we are interested in this section is expressed in the limit $r\to \infty$, from now on we will omit this information.

Our task now is to find the asymptotic form of the TOV equation (\ref{tov}). We first make the assumption that the energy density $\rho(r)$ falls off at least as quickly as $1/r^3$ at infinity, which implies that $m(r)$ has, at most, a logarithmic divergence. This assumption ensures that the radial component of the metric satisfies $g_{rr}=(1-2m/r)^{-1}\sim 1$, which is a necessary condition for asymptotic flatness. Observe that this assumption is valid for both density profile models of this work. Now let us investigate the consequences for the asymptotic behavior of $p(r)$. Consider the TOV equation in canonical form
\begin{equation}
    p^{\prime} + \kappa_2 p^{2} + \kappa_1 p + \kappa_0 = 0,\label{riccati}
\end{equation}
where the coefficient functions are given by
\begin{align}
    \kappa_2=\frac{4\pi r^2}{r-2m}, \
    \kappa_1=\frac{m+4\pi r^3\rho}{r(r-2m)}, \
    \kappa_0=\frac{\rho m}{r(r-2m)}-\frac{2\sigma}{r}.
    \label{riccaticoeffs}
\end{align}
For the EOS (\ref{eos}), $\kappa_0=(1-2\xi)\rho m/r(r-2m)$. In order to approximate the solution to the TOV equation we will use the method of dominant balance ~\cite{Bender1999}. It consists of making an initial assumption about the equation in question, yielding a simpler equation that we can solve exactly. If this solution confirms the initial assumption, it represents a consistent asymptotic behavior of the solution to the original problem. There are two consistent asymptotic behaviors for the solution $p(r)$ at infinity. We discuss them below.

\subsubsection{Quadratic branch}

The first branch is achieved by assuming that $\kappa_1 p$ and $\kappa_0$ are negligible as $r\to\infty$. With this, only the quadratic term remains and Eq.~(\ref{riccati}) is simplified to 
\begin{equation}
    p'\sim -\kappa_2p^2\sim -4\pi r  p^2,
\end{equation}
whose solution, assuming that $p\to 0$ at infinity, is $1/2\pi r^2$. We therefore say that the TOV solution is asymptotic to this function, i.e.
\begin{equation}
    p\sim p_\text{quad}=\frac{1}{2\pi r^{2}}.
    \label{quadraticbranch}
\end{equation}
If we take this solution and verify our initial assumption, we conclude that it is indeed a consistent behavior for $p(r)$. Observe that the above asymptotic expansion is, at least in the dominant contribution, completely independent of either density profile or anisotropy EOS. Observe also that this expansion exhibits undesirable physical properties. Firstly, it explains the DEC violation seen in Fig.~\ref{fig:DEC}, since $p\gg \rho$ for any density decaying faster than $1/r^{2}$. Secondly, the barotropic radial sound speed squared $p'/\rho'$ diverges at infinity. Lastly, observe that this branch spoils asymptotic flatness, since the redshift equation given in (\ref{fieldeqf}) can be written asymptotically as $f'/f\sim4/r$, yielding $f\propto r^4$ for this branch. Nevertheless, this is the behavior of the numerical solutions of the TOV equation integrated from the inside out, as seen in Fig.~\ref{fig:quadratic_branch}. Observe that all curves from both density profile approach the universal profile (\ref{quadraticbranch}) at large radii. As we will discuss shortly, the reason for this phenomenon is that this branch is an attractor. Curves with larger-$\xi$ values approach $p_\text{quad}$ faster, which explains the observation, from Fig.~\ref{fig:DEC}, that such larger-$\xi$ value solutions violate the DEC at smaller radial coordinate values, i.e. closer to the black hole.

\subsubsection{Newtonian branch}

The second branch is achieved by assuming that $\kappa_2 p^2$ and $\kappa_1 p$ are negligible. The resulting equation is 
\begin{equation}
    p'\sim -\kappa_0\sim (2\xi-1)\frac{\rho m
    }{r^2},
    \label{TOVNewton}
\end{equation}
which is exactly the Newtonian or weak-field limit of the TOV equation \cite{Wald1984} supplemented by the EOS (\ref{eos}). Before integration, we need to determine the asymptotic behavior of $\rho$ and $m$ for the density profiles. From Eqs.~(\ref{hernquistdensity})-(\ref{nfwmass}), we find
\begin{equation}
    \rho_\text{H}\sim \frac{M_\text{H} \tilde{a}}{2\pi r^4},\quad m_\text{H}\sim M^\text{total}_\text{H}= M_\bh+M_\text{H},
\end{equation}
and
\begin{equation}
    \rho_\text{NFW}\sim \frac{M_\text{NFW}}{4\pi r^3},\quad m_\text{NFW}\sim M_\text{NFW}\log (r/\tilde{a}),
\end{equation}
where $\tilde{a}=a+r_\inn$. Substituting these expansions in Eq.~(\ref{TOVNewton}) and integrating, we arrive at
\begin{equation}
    p_\text{H} \sim (1-2\xi)\frac{M_\text{H} M^\text{total}_\text{H}\tilde{a}}{10\pi r^{5}},
    \label{pHasympt}
\end{equation}
and
\begin{equation}
    p_\text{NFW} \sim (1-2\xi)\frac{M_\text{NFW}^2\log (r/\tilde{a})}{16\pi r^4},
    \label{pNFWasympt}
\end{equation}
where we are assuming that $p\to0$ at infinity. Once again, these solutions can be used to confirm the dominant balance assumption and therefore are consistent asymptotic expansions. Observe that the  expansions above are negative for $\xi>1/2$, a direct contradiction with the initial assumptions of this work. We will resolve this issue in Subsection \ref{subsec:access}. 

We argue that this second branch is more meaningful physically, since it can be justified as the Newtonian limit of the TOV equation. This branch also exhibits desirable physical properties, such as the non-violation of neither the DEC nor the causality principle at infinity. Additionally, the spacetime associated with this branch can be made asymptotically flat, as we conclude by taking the asymptotic form of the redshift equation, given by Eq.~(\ref{fieldeqf}). We find
\begin{equation}
    \frac{f'}{f}=\frac{2(m+4\pi r^3p)}{r(r-2m)}\sim\frac{2m}{r^2}.
\end{equation}
From the mass function expansions above, and imposing $f\to1$ at infinity, we arrive at
\begin{equation}
    f_\text{H}\sim 1-\frac{2M^\text{total}_\text{H}}{r},
\end{equation}
and
\begin{equation}
    f_\text{NFW}\sim 1-\frac{2M_\text{NFW}}{r}\log\left(\frac{r}{\tilde{a}}\right).
\end{equation}
The Hernquist configurations are therefore asymptotically flat, with ADM mass $M^\text{total}_\text{H}$, whereas the NFW configurations, whose mass function diverges logarithmically, see Eq.~(\ref{nfwmass}), approach the Minkowski metric only in the weaker sense, $f,h\to1$.

\subsubsection{Branch stability}

Despite both being asymptotically consistent, the two branches discussed above are not on equal footing from the dynamical point of view. The quadratic branch $p_\text{quad}$ is in fact an attractor, while the Newtonian branch $p_\text{N}$ is a razor-thin separatrix. 

We can show the stable character of $p_\text{quad}$ by studying the evolution of a linear perturbation $\delta p$ around it, governed by the TOV equation (\ref{riccati}). The resulting asymptotic relation is $\delta p'\sim -(4/r)\delta p$, whose solution is $\delta p\sim A/r^4$, a perturbation that vanishes much faster than $p_\text{quad}\propto 1/r^2$. If we repeat this linear stability analysis for the Newtonian branch, the asymptotic relation for $\delta p$ is now $\delta p'\sim -(m/r^2)\delta p$, whose solution can be written as $\delta p\sim\delta p_0 \exp[-\int (m/r^2) dr]\sim\delta p_0$. In other words, linear perturbations around $p_\text{N}$ tend to a constant as $r\to\infty$ for both density profile models.

On the other hand, we can uncover the unstable character of $p_\text{N}$ by retaining the $\delta p^2$ contribution in the stability analysis. The resulting relation now becomes $\delta p'+4\pi r  \delta p^2\sim-(m/r^2)\delta p$. From this we can make the following observations: if $\delta p$ is initially positive, as $r$ increases, the quadratic term eventually dominates and therefore $\delta p$ will enter the quadratic branch. Since $p_\text{quad}\gg p_\text{N}$, the entire perturbed pressure transitions to the quadratic branch. Alternatively, if $\delta p$ is initially negative, the linear stability analysis is sufficient to conclude that the perturbation will reach a constant negative value $\delta p_0$, which eventually dominates $p_\text{N}$, thus producing a perturbed pressure that ultimately becomes negative. The Newtonian branch thus corresponds to a separatrix, i.e., an isolated solution of the first-order equation (\ref{riccati}) that separates its phase space into two regions of distinct asymptotic behaviors. The quadratic branch, on the other hand, is a stable attractor. In particular, this feature explains the convergent behavior of numerical solutions in Figs. \ref{fig:radialpressure} and \ref{fig:quadratic_branch}. 

\subsection{Accessing the Newtonian branch}\label{subsec:access}

Now let us address the conflict between the inner boundary condition $\xi>1/2$ and the asymptotic expansions for $p(r)$, in the Newtonian branch, given by Eqs. (\ref{pHasympt}) and (\ref{pNFWasympt}). Observe that if $\xi > 1/2$, then the physically acceptable asymptotic behavior would require $p(r)$ to be asymptotically negative, which we are not allowing. A simple way out of this contradiction is to observe that the two conditions are imposed in different places ($r = r_\inn$ and $r \to \infty$), and therefore we can make them compatible by assuming a varying asymptotic parameter $\xi(r)$. This function needs to connect two values: $\xi_\inn\equiv\xi(r_\inn)$, which must be greater than $1/2$, and $\xi_{\infty}\equiv\lim_{r\to\infty}\xi(r)$, which must be less than $1/2$ in order to prevent asymptotically negative pressures. Naturally, in this new context, all of the near-boundary analysis and results of Secs.~\ref{sec:model} and~\ref{sec:dissecting} carry over with $\xi\to\xi_\inn$. 

Regarding the asymptotic parameter value $\xi_{\infty}$, there is a further restriction that follows from the asymptotic analysis. Observe that, from Eqs. (\ref{pHasympt}), (\ref{pNFWasympt}) and (\ref{eos}), we can write the following expansions for the tangential pressure
\begin{align}
    q_\text{H}&\sim(1+3\xi_\infty)\frac{M_\text{H}M^{tot}_\text{H}\tilde{a}}{10\pi r^5},\\
    q_\text{NFW}&\sim(1+2\xi_\infty)\frac{M_\text{NFW}^2\log(r/\tilde{a})}{16\pi r^4},
\end{align}
so that nonnegative pressures at large radii require $-1/3\leq\xi_\infty<1/2$ (Hernquist) and $-1/2\leq\xi_\infty<1/2$ (NFW), thus providing a lower bound for $\xi_\infty$. After establishing the appropriate interval for $\xi_\infty$ values, our choice will be the most natural: setting $\xi_\infty=0$. In other words, we assume that the fluid configuration is exactly (rather than asymptotically) isotropic at large distances.

\begin{figure}[t!]
    \centering
    \includegraphics[width=\linewidth]{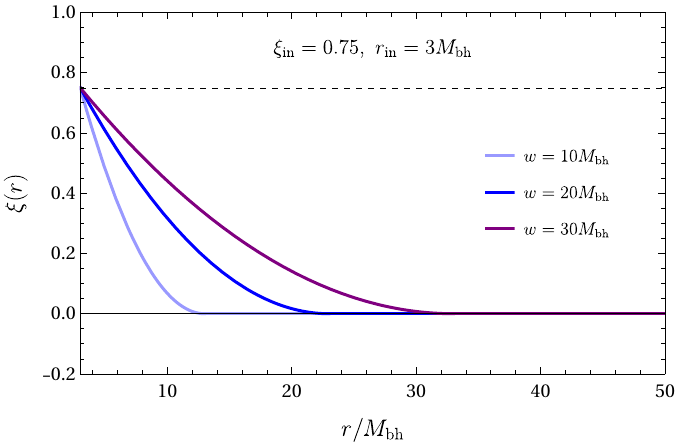}
    \caption{Plots of the interpolation function $\xi(r)$ given by Eq. (\ref{interpolation}) for various values of $w$, $r_\inn=3M_\bh$ and $\xi_\inn=0.75$.}
    \label{fig:interpolation}
\end{figure}

\begin{figure*}[t!]
    \includegraphics[width=.49\textwidth]{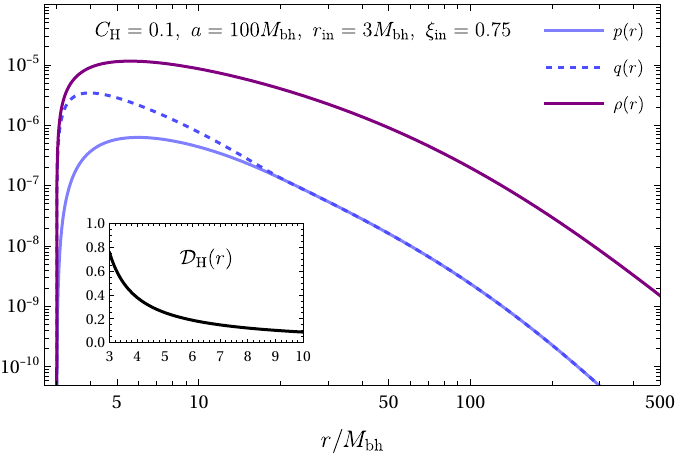}
    \includegraphics[width=.49\textwidth]{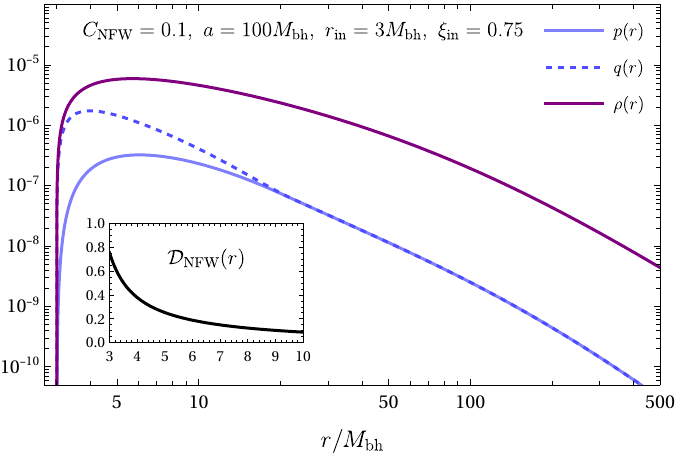}
    \caption{\justifying Plots of the Newtonian branch numerical solutions for the radial and tangential pressures $p(r)$ and $q(r)$, together with the energy density $\rho(r)$ for the Hernquist (left) and NFW (right) models. The inset plots show the DEC function $\mathcal{D}(r)=q/\rho$. The solutions were constructed following the procedure described in Sec. \ref{subsubsec:inward}. The parameters used are $C=0.1$, $a=100M_\bh$, $r_\inn=3M_\bh$ and $\xi_\inn=0.75$. 
    }
    \label{fig:inward}
\end{figure*}

The task now is to find the simplest interpolation between $\xi_\inn$ and $\xi_\infty=0$ that still retains physical plausibility, such as the continuity of the derivatives of matter variables at the boundaries. We propose the following function
\begin{equation}
    \xi(r)=
    \begin{cases}
        \xi_\inn\left(1-\frac{r-r_\inn}{w}\right)^2,\quad & r_\inn\leq r \leq r_{\rm iso},\\
        0, \quad & r>r_{\rm iso},
    \end{cases}
    \label{interpolation}
\end{equation}
where $w$ is the width of the transition region, and $r_{\rm iso}=r_\inn+w$ marks the end of it. This particular interpolation ensures that $\sigma(r)$ has a continuous first derivative at $r_{\rm iso}$. In Fig. \ref{fig:interpolation}, we plotted Eq. (\ref{interpolation}) for different values of $w$ in order to illustrate the chosen interpolation. 

\subsubsection{Inward integration and fine-tuning}
\label{subsubsec:inward}

There is an additional important issue that we need to address. The asymptotic condition $\xi_\infty<1/2$ is necessary but not sufficient for the solution to reach the Newtonian branch. Since the latter is a separatrix solution to the TOV equation, and $p(r_\inn)=0$ already fixes the solution of Eq.~(\ref{tov}) uniquely, the problem becomes a two-point boundary value problem: for a given density profile, $\xi_\inn$ value, and fixing $\xi_\infty=0$, the width $w$ must be fine-tuned to a critical value $w^*$ in order to access the Newtonian branch solution. Since a larger transition region means a larger anisotropy-induced boost of the gradient $p'(r)$, as we discussed in Sec. \ref{sec:innerBC}, we conclude that if $w>w^*$ the solution is attracted to the quadratic branch, while for $w<w^*$ the radial pressure becomes negative at a finite radius. 

Given the delicate nature of the problem, in order to access the Newtonian branch we adopted the following numerical strategy: (i) choose the density profile and the input parameter values $(C,a,r_\inn,\xi_\inn)$; (ii) set a sufficiently large outer radius $R$, way beyond the anisotropic transition region; (iii) estimate the Newtonian branch pressure at the outer radius using $p_\text{N}(R)=\int_R^\infty \rho m/s^2 ds$; (iv) numerically integrate the exact TOV equation inward\footnote{Being a separatrix, the Newtonian branch repels outward integration but attracts inward integration. Due to the large distances involved, the change of variables $t=\log r$ and $Y=4\pi r^2 p$ was used.}, from $R$ to $r_\inn$, using $p_\text{N}(R)$ as the initial condition; (v) employ a root-finding method to impose the inner boundary condition $p(r_\inn;w^*)=0$, thereby determining the critical transition width $w^*$; and (vi) verify the convergence of $w^*$ by increasing the outer radius $R$ and the numerical working precision.

\begin{table}[t!]
\centering
\setlength{\tabcolsep}{10pt}
\begin{tabular}{c|c c c}
\hline\hline
$w^*/M_\bh$ & $\xi_\inn=0.51$ & $\xi_\inn=0.75$ & $\xi_\inn=1.00$ \\ 
\hline
Hernquist & 458.7 & 18.54 &  9.685 \\ 
NFW & 483.8 & 18.95 &  9.871 \\ 
\hline\hline
\end{tabular}
\caption{\justifying Approximate $w^*$ values for different $\xi_\inn$ values and for both density models of interest.}
\label{table:width}
\end{table}

In Table \ref{table:width}, we present the approximate values of $w^*$ obtained using the root-finding method described above, for the fixed input parameters $C=0.1$, $a=100M_\bh$ and $r_\inn=3M_\bh$, and three different values of $\xi_\inn$. We observe that smaller values of $\xi_\inn$ lead to larger critical transition widths. This behavior can be qualitatively understood as a consequence of the fine-tuned nature of the setup: a smaller $\xi_\inn$ yields a smaller magnitude of the pressure gradient $p'(r)$ throughout the transition region, thus requiring a wider region to compensate and successfully access the Newtonian branch solution. In Table \ref{table:convergence}, we check the convergence of the critical width value by increasing the outer radius $R$. We used the same input parameters of Table \ref{table:width} and fixed $\xi_\inn=0.75$. The order of magnitude of the relative errors $\delta w^*=[w^*(R_i)-w^*(R_{i-1})]/w^*(R_i)$ is also presented, indicating the convergence of $w^*$ for larger $R$ values. 

In Fig.~\ref{fig:inward}, we present the numerical solutions for the radial pressure $p(r)$ corresponding to the Newtonian branch of both density profile models, on a logarithmic scale, following the numerical prescription described above. The tangential pressure $q(r)=p(r)+\sigma(r)$ and the energy density $\rho(r)$ are also plotted for comparison. The inset plots display the DEC function $\mathcal{D}(r)$, previously defined in Eq.~(\ref{decfunction}). We adopt the same input parameters as in the previous analysis and fix $\xi_\inn=0.75$. As expected, pressure isotropy is recovered at the outer boundary of the transition region, located at $r_{\rm iso}=r_\inn+w^*\approx22M_\bh$ (see Table~\ref{table:width}), beyond which the radial and tangential pressures coincide. Furthermore, the energy density $\rho(r)$ exceeds both pressure components in magnitude throughout the radial interval considered, as confirmed by the inset plots, which show the DEC is satisfied over the entire interval. The numerical results thus corroborate, for the parameter configuration considered, the physical properties of the Newtonian-branch solutions anticipated by the asymptotic analysis. 

We conclude that globally admissible configurations are thus possible within this framework, but at the cost of introducing a radially varying anisotropy parameter and employing a fine-tuning procedure to either the inner parameter $\xi_\inn$ or the  transition width $w$.

\begin{table}[t!]
\centering
\setlength{\tabcolsep}{5pt}
\begin{tabular}{c|c c c c}
\hline\hline
$R/M_\bh$ & $w^*_\text{H}/M_\bh$ & $|\delta w^*_\text{H}|$ & $w^*_\text{NFW}/M_\bh$ & $|\delta w^*_\text{NFW}|$ \\ 
\hline
$10^3$   & 18.54 & -         & 18.95 & - \\ 
$10^4$  & 18.54 & $10^{-8}$ & 18.95 & $10^{-6}$ \\ 
$10^5$ & 18.54 & $10^{-13}$ & 18.95 & $10^{-10}$ \\ 
\hline\hline
\end{tabular}
\caption{\justifying Checking the convergence of $w^*$ as $R$ increases, for both density models of interest. The magnitude of the relative errors $\delta w^*$ is shown.}
\label{table:convergence}
\end{table}

\section{Conclusions}\label{sec:conclusion}

In this work we have investigated whether static, spherically symmetric matter distributions surrounding a black hole can emerge from an inner vacuum region. Our main results can be summarized as follows. 

\begin{enumerate}[(i)]
    \item  A perfect fluid with nonnegative density and pressure cannot do so: the isotropic TOV equation, together with the boundary condition $p(r_\inn)=0$, forces $p(r)$ to vanish identically. Pressure anisotropy is therefore a necessary ingredient, and its gradient at $r_\inn$ must satisfy Eq.~(\ref{anisocondition}).
    
    \item The quasi-local EOS (\ref{eos}) implements this condition for $\xi\geq1/2$ and contains the Einstein cluster as the marginal case $\xi=1/2$. 
    
    \item  Near the inner boundary, the DEC requires $r_\inn\geq(\xi+2)M_\bh$, generalizing the Einstein-cluster bound $r_\inn\geq5M_\bh/2$~\cite{Shen2025}. The same bound follows from a necessary condition for subluminal sound speeds under a homogeneous-perturbation prescription.
    
    \item In the Einstein cluster case, this prescription yields a tangential sound speed that is regular everywhere, unlike the barotropic estimate $q'/\rho'$, and that becomes superluminal at a compactness slightly below the one at which new light rings appear. These configurations are, moreover, potentially unstable against cracking in the sense of Ref.~\cite{Abreu2007}. 
    
    \item  The same EOS reproduces the uniform-density anisotropic stars of Ref.~\cite{DevGleiser2002}, interpolating between the Schwarzschild interior and the Florides solutions.
    
    \item At large radii, solutions with constant $\xi>1/2$ are unavoidably attracted to the so-called quadratic branch, $p\sim 1/2\pi r^2$, that violates the DEC and causality, spoils asymptotic flatness. Positive pressures at infinity require $\xi<1/2$ asymptotically, and a radially varying anisotropy parameter can connect both regimes only if the width of the transition region is fine-tuned.
\end{enumerate}

These results show that the inner-boundary conditions alone do not guarantee the global physical admissibility of anisotropic black hole environments, and that prescribing the density profile independently of the stress response of the matter generically leads to pathologies far from the black hole. A natural way forward is to derive the anisotropy from a microscopic model, e.g., kinetic theory for collisionless matter~\cite{Andreasson:2011ng,Jabiri2021}, or to parametrize the environment through quantities that make the global constraints manifest~\cite{Ghosh:2026fbr}. It would also be interesting to extend the present analysis to rotating environments, to study the radial and nonradial stability of these configurations beyond the local cracking criterion, and to assess the impact of the inner boundary on observables related to quasinormal modes, black hole imaging, and extreme-mass-ratio inspirals.

\subsubsection*{Tool and computational resource disclosure}
Suggestions by AI tools such as ChatGPT and Claude were used in the research process. However, all the statements of this work are due to the authors. The authors take full responsibility for the content of the publication.

\section*{Acknowledgements}
C.F.B.M. thanks the Universidad Complutense de Madrid for its kind hospitality during the preparation of this work. C.F.B.M., and D.S.F acknowledge Coordenação de Aperfeiçoamento de Pessoal de Nível Superior– Brasil (CAPES)– Finance Code 001, Fundação Amazônia de Amparo a Estudos e Pesquisa (FAPESPA), and Conselho Nacional de Desenvolvimento Científico e Tecnológico (CNPq). M.E.R thanks CNPq - Brazil, for partial financial support.   L. A. L. is supported by CNPq/PDJ 152016/2025-2. DRG is supported  Spanish National Grants PID2022-138607NB-I00, and CNS2024-154444, funded by MICIU/AEI/10.13039/501100011033 (“ERDF A way of
making Europe”, “PGC Generacion de Conocimiento”) and FEDER, UE. 

\appendix

\section{Can a local closure do the same job?} \label{appendA}

The EOS (\ref{eos}) is quasi-local, since it depends on the mass function through the compactness $2m/r$. It is natural to ask whether a relation involving only the fluid variables, $\sigma=F(\rho,p)$, could play the same role. Close to the inner boundary the answer is affirmative: since $m\to M_\bh$ there, Eq.~(\ref{eos}) reduces to $\sigma\simeq\kappa\rho$, with $\kappa\equiv\xi M_\bh/(r_\inn-2M_\bh)$, and the local closure $q=p+\kappa\rho$ reproduces all the near-boundary results of Secs.~\ref{sec:model} and~\ref{sec:EC}. In particular, the condition (\ref{anisocondition}) becomes $\kappa>M_\bh/[2(r_\inn-2M_\bh)]$, while the DEC at $r_\inn$ becomes $\kappa\leq1$.

Globally, however, no smooth local closure can do the same job. At the inner boundary and at infinity the fluid variables all vanish, $(\rho,p,q)\to0$. If $F$ is differentiable for low density and pressure, it has a unique linearization there,
\begin{equation}
    \sigma\simeq \beta\rho-\lambda p,
    \label{locallinear}
\end{equation}
with constants $\beta$ and $\lambda$. At the inner boundary $p/\rho\to0$, so that the condition (\ref{anisocondition}) requires $\beta>M_\bh/[2(r_\inn-2M_\bh)]>0$. At large radii, on the other hand, the weak-field limit of Eq.~(\ref{tov}) for a generic anisotropy, $p'\simeq-\rho m/r^2+2\sigma/r$, can be written as
\begin{equation}
    \left(r^2p\right)'\simeq2rq-\rho m.
    \label{virial}
\end{equation}
For $\rho\sim Ar^{-n}$ with $n>2$, as for both profiles considered here, the term $\rho m$ is subleading with respect to $2rq$ if $q\propto\rho$, and Eqs.~(\ref{locallinear}) and (\ref{virial}) give
\begin{equation}
    \frac{p}{\rho}\to\frac{2\beta}{2\lambda-n},\qquad\frac{q}{\rho}\to-\frac{(n-2)\,\beta}{2\lambda-n},
\end{equation}
so that $p$ and $q$ have opposite signs at large radii whenever $\beta\neq0$ (the marginal case $2\lambda=n$ only introduces logarithmic corrections, with the same conclusion). Nonnegative pressures at large distances therefore require $\beta=0$, in contradiction with the inner-boundary requirement $\beta>0$. This obstruction has a clear physical meaning: Eq.~(\ref{virial}) shows that, for both $p$ and $q$ to be positive, the tangential stresses at large radii cannot exceed the scale $\rho m/r$ set by the gravitational potential, i.e., $p/\rho$ and $q/\rho$ must vanish as the potential does. The anisotropy must therefore ``know'' the potential, which is not a fluid variable. The factor $m/(r-2m)$ in Eq.~(\ref{eos}) supplies precisely this information: in the Einstein cluster it is the squared velocity of the circular orbits, $v^2=m/(r-2m)$, so that $q/\rho=v^2/2$ [cf.~Eq.~(\ref{ec})]. For collisionless matter there is no reason to expect a local EOS, since the stresses are determined by the particle orbits, and hence by the gravitational field~\cite{Andreasson:2011ng}. Quasi-local closures are thus physically natural in this context.

\section{\texorpdfstring{Classification of the point $r=\infty$}{Classification of the point r = infinity}} \label{appendB}

In order to determine whether or not we can estimate a solution to the TOV equation (\ref{tov}) with a Taylor or a Frobenius series around $r=\infty$, we need to determine if this point is an ordinary, regular singular or irregular singular point~\cite{Bender1999}. If we are not dealing with an ordinary or regular singular point, the natural analytic tool available to make this estimation is asymptotic analysis. The first step is to write the TOV equation in the canonical form (\ref{riccati}), with the coefficients given in Eq.~(\ref{riccaticoeffs}). As a quick aside, observe that in the context of the EOS (\ref{eos}), if we set $\xi=1/2$, then $\kappa_0=0$ and Eq.~(\ref{riccati}) becomes a simple Bernoulli equation whose solution identically vanishes for the boundary condition $p(r_\inn)=0$, once again confirming the Einstein cluster limit of the model. Now back to the generic case, Eq.~(\ref{riccati}) is an example of a Riccati equation, which can be transformed into a linear second order equation by making the substitution $p=s'/(\kappa_2 s)$. We find
\begin{equation}
    s''+\gamma_1(r)s'+\gamma_0(r)s=0\label{linear},
\end{equation}
where the new coefficient functions are given by $\gamma_1=\kappa_1-\kappa_2'/\kappa_2$ and $\gamma_0=\kappa_2\kappa_0$.

The next step is to use the transformation $r=1/x$ to map $r=\infty$ to the origin. After the substitution, Eq.~(\ref{linear}) becomes
\begin{equation}
    s''+\Gamma_1(x)s'+\Gamma_0(x)s=0,
\end{equation}
where the prime now denotes a derivative with respect to $x$ and the coefficient functions are given by
\begin{align}
    \Gamma_1(x)&=\frac{2x-\gamma_1(x)}{x^2}=\frac{4\pi\rho+3x^2(1-3mx)}{x^3(1-2mx)},\\
    \Gamma_0(x)&=\frac{\gamma_0(x)}{x^4}=\frac{4\pi}{x^4(1-2mx)}\left(\frac{\rho m x}{1-2mx}-2\sigma\right),
\end{align}
where the matter variables $m,\rho$ and $\sigma$ are taken as functions of $x$. Now we are finally in position to classify the point $x=0$ ($r=\infty$). Following Ref.~\cite{Bender1999}, $x_0$ is an ordinary point if the coefficient functions $\Gamma_1$ and $\Gamma_0$ are both analytic at this point. If $\Gamma_1$ and $\Gamma_0$ are not both analytic, but $(x-x_0)\Gamma_1$ and $(x-x_0)^2\Gamma_0$ are, then $x_0$ is called a regular singular point. Otherwise, $x_0$ is called an irregular singular point. For the Hernquist model, $\rho$, $m$ and $\sigma$ are analytic at $x=0$, with $\rho=\mathcal{O}(x^4)$ and $\sigma=\mathcal{O}(x^5)$, so that $x\Gamma_1\to3$ and $\Gamma_0=\mathcal{O}(x)$: $r=\infty$ is a regular singular point. For the NFW model, instead, the mass function contains the term $-M_\text{NFW}\log x$, so that the coefficient functions are not even meromorphic at $x=0$ (they have a logarithmic branch point there), and $r=\infty$ is not a regular singular point. In other words, we can only construct a Frobenius series for the TOV solution $p(r)$ around $r=\infty$ for the Hernquist model, while the asymptotic expansion can be used to estimate $p(r)$ for both density profile models.

\bibliography{references}

\end{document}